\documentclass[journal]{IEEEtran}

\ifdefined\pdfminorversion
\fi

\usepackage[T1]{fontenc}
\usepackage{amsmath,amssymb,mathrsfs}
\usepackage{graphicx}
\usepackage{booktabs,array}
\usepackage{xurl}
\usepackage[hidelinks]{hyperref}
\graphicspath{{images/}}
\input{glyphtounicode}
\pdfglyphtounicode{summationdisplay}{2211 FE02}
\pdfglyphtounicode{integraldisplay}{222B FE02}
\pdfglyphtounicode{bracketleftBigg}{005B FE04}
\pdfglyphtounicode{bracketrightBigg}{005D FE04}
\hypersetup{pdftitle={A Relative Metric for Targeted Resilience of Distribution Networks},pdfsubject={IEEE Transactions manuscript draft}}

\begin{document}
\bstctlcite{IEEEnameLimit}

\title{A Relative Metric for Targeted Resilience of Distribution Networks}

\author{Pedro~M.~A.~Marques, Jo\~ao~M.~F.~Barros, Diogo M. V. P. Ferreira, Pedro M. S. Carvalho
  \thanks{Pedro~M.~A.~Marques (e-mail:pedro.almeida.marques@tecnico.ulisboa.pt), Jo\~ao~M.~F.~Barros (e-mail: joao.f.barros@tecnico.ulisboa.pt)  and \mbox{Pedro}~M.~S.~Carvalho (e-mail:pcarvalho@tecnico.ulisboa.pt)  are with IST,
University of Lisbon and INESC-ID, Lisbon, Portugal.}
  \thanks{Diogo~M.~V.~P.~Ferreira  (e-mail:diogomvpferreira@tecnico.ulisboa.pt) is with INESC-ID, Lisbon, Portugal.}}

\markboth{}{A Relative Metric for Targeted Resilience of Distribution Networks}

\maketitle

\begin{abstract}
A national resilience target for distribution networks must define what constitutes a comparable improvement in regions that differ in geography, load density, and exposure to extreme events. This paper defines resilience in terms of expected service loss, calculated by integrating criticality-weighted unmet demand over the restoration period. It sets a relative metric for resilience by comparing the expected service loss of a given network with that of a local reference, restored under the same operational conditions. The target for resilience is then expressed as a relative metric threshold, interpreted as the minimum fraction of the local reference expected loss that all networks must avoid under expected hazards. The paper presents the background and definitions needed to model loss  recovery in distribution networks and explains the rationale for defining the metric and setting the target.

\end{abstract}


\IEEEpeerreviewmaketitle

\section{Introduction}
\IEEEPARstart{C}{limate} change is projected to increase both peak tropical-cyclone wind speeds and the proportion of intense tropical cyclones~\cite{ipcc}. Such extreme weather events can lead to significant electricity supply disruptions~\cite{influence}. For the United States, Rice et al.~\cite{rice} estimate a 34\% increase in mean tropical-cyclone outage risk by the end of the century under a strong warming scenario, with substantial variation across locations. This spatial variation raises a question for the regulator. How can one national resilience requirement guide investment in regions where the same type of event can cause very different losses?

Resilience of a system can be understood as its ability to maintain and recover its functions when exposed to extreme events~\cite{ieee}. For power systems, this entails limiting the extent, severity and duration of service degradation~\cite{cigre}. Distribution system operators (DSOs) can plan for such events through reinforcement or redundancy measures~\cite{paul}. Reinforcement reduces the likelihood of line failure, while redundancy provides alternative supply routes. Both can change the amount of demand interrupted and the time taken to restore supply~\cite{panteli}.

\begin{figure*}[!t]
\centering
\includegraphics[width=.98\textwidth]{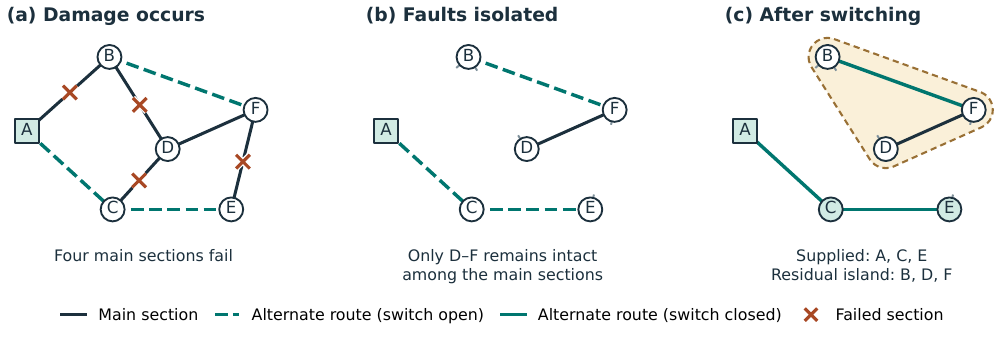}
\caption{Damage (a), fault isolation (b) and switching (c) before crew restoration. A is the substation. In (c), C and E regain supply. The shaded group B--D--F remains disconnected from A and forms one island.}\label{fig:phase}
\end{figure*}

One way to evaluate proposed investments in network resilience is to estimate the loss of supply those investments would avoid. Ahmad and Dobson~\cite{ahmad} replay utility outages to estimate how stronger assets or faster restoration would have changed customer-hours. Tan et al.~\cite{tan} select lines to reinforce under a budget and report the fraction of priority-weighted interruption time avoided relative to the network before reinforcement. In both cases the existing network is used as a reference against which the incremental benefits of resilience investments are measured.

Investment planning can be guided by explicit requirements on the level of service to be maintained under extreme events. Yin et al.~\cite{yin} constrain expected energy not supplied during windstorms and calculate the cost of successively tighter requirements. Sadeghian-Jahromi et al.~\cite{sadeghian} prescribe a percentage reduction in the cost of interrupted load on a given test network when selecting switches and storage. In both cases the planner specifies an acceptable loss or an improvement in interruption performance before selecting the investments.

To provide a meaningful basis for assessing recovery performance, Levi et al.~\cite{levi} uses representative networks to evaluate reliability, assessing alternative investment strategies against optimized reference networks and benchmarking performance between DSOs using common benchmark networks. Reed et al.~\cite{reed_methodology_2009} proposes a definition of resilience of an electrical system in reference to the ideal performance state of the system during the outages.

Establishing minimum resilience requirements at the national level calls for a consistent basis for assessing improvements in service continuity across diverse distribution networks, i.e., a consistent choice of both the reference network and the recovery process.
We propose expressing resilience targets as the fraction of the loss to be avoided in each territory relative to the loss expected if the network would be designed to meet supply requirements without explicitly accounting for resilience.
We use a feasible minimum spanning tree (MST) for this purpose together with a set of simple rules for restoring supply to disconnected parts of the network.

The paper makes two contributions.
\begin{itemize}
\item It proposes to measure resilience as the fraction of loss avoided over the recovery period using a local reference and a common restoration process. This credits past investments independently of the local availability of crews and restoration required times.
\item It formulates the choice between redundancy and reinforcement as a least-cost investment problem subject to one national resilience target.
\end{itemize}

Section~II describes the network and hazard models, and the recovery process. Section~III defines the metric and the planning problem. Section~IV illustrates the proposed approach comparing four designs in two regions. Section~V concludes the paper.

\section{Background}
\subsection{Network and Hazard Modeling}
Distribution networks can be represented by an undirected graph $G=(V_G,E_G)$, with nodes (vertices) $V_G$ and edges $E_G$. Nodes are representative of substations and delivery points, while edges are representative of electric lines. Distribution networks are usually operated in radial configuration, with normally open points (NOPs) available for switching purposes.

The impact of a type of extreme event on $G$ can be expressed as a vector of random variables $\textbf{h}=[H_1,...,H_{\#E_G}]$ where:
\[
 H_i\sim\mathrm{Bernoulli}(p_i),\quad i=1\, ...\, \#E_G
\]
and $p_i$ is the probability of failure of line $i$, which depends on the intensity of the type of extreme event and the corresponding line properties.

In this paper, resilience is evaluated after the extreme event, fault isolation and switching of NOPs have occurred. This process is presented in Fig.~1 and illustrates which delivery points regain supply by switching and which must wait for intervention, such as new line repair (or replacement) or mobile generator connection. As illustrated, closing the NOP between $(B,F)$ connects $B$ to $D$ and $F$, but all three delivery points still lack a path to substation $A$. We define an \emph{island} as a set of connected unsupplied nodes that have no connection to a substation. In the case of the illustrative example of Fig.~1, there is a single island composed by nodes $\{B,D,F\}$.

\subsection{Loss Curve}
Let $s$ be the supply needed to satisfy demand $d$ in network $a$. When impacted by a type of extreme event $\textbf{h}$, the supply of $a$ may be compromised due to the failure of lines. This way, the expected loss at each delivery point $i$ at time instant $t$ can be expressed as:
\begin{equation}
 \ell_i(t\mid a,\textbf{h})=w_i\left(d_i(t)-\mathbb E\left[s_i(t)\mid a,\textbf{h}\right]\right)
 \label{eq:delivery}
\end{equation}
where $w_i$ is a non-negative weight that reflects the relative criticality of supply to delivery point $i$.

Building on the previously defined loss in \eqref{eq:delivery}, a loss curve for a grid $a$ subject to a given type of extreme event $\textbf{h}$ can be defined over time as:
\begin{equation}
 \mathscr{L}(a,\textbf{h})=\int_0^T\sum_{i=1}^{N}\ell_i(t\mid a,\textbf{h})\,dt
 \label{eq:loss}
\end{equation}

The loss for all $N$ delivery points over the interval $[0,T]$ can be expressed on the recovery process of the islands that remain unsupplied. 

\subsection{Recovery Process}
Let the recovery process start after all islands have been formed, i.e., after the switching of all NOPs have occurred. This way, the expected loss of each island $m$ can be expressed as:
\begin{equation}
 \lambda_m(t\mid a,\textbf{h})=\sum_{i\in\Omega_m}\ell_i(t\mid a,\textbf{h})
 \label{eq:island}
\end{equation}
where $\Omega_m$ is the set of delivery points belonging to island $m$.

These islands constitute the discretized loss that will be supplied throughout the recovery process. Thus, the cumulative losses of the recovery trajectory \eqref{eq:trajectory} can be rewritten as:
\begin{equation}
 \mathscr{L}(a,\textbf{h})=\mathbb E\left[\int_0^T\sum_{m=1}^{M}\lambda_m(t\mid a,\textbf{h})\,dt\right]
 \label{eq:trajectory}
\end{equation}
where $M$ is the number of islands.

\section{Proposed Resilience Metric}
To set a consistent and proportionate resilience target across distinct distribution network territories, a relative metric is needed. The relative status is necessary to accommodate the substantial differences in geography, load density, network characteristics, and exposure to extreme events between territories. But being relative is not sufficient. Defining resilience relative to a physically feasible reference network is key to mitigate the effects of modelling assumptions and simplifications, particularly those concerning the restoration process. For example, assuming that a single crew restores all disconnected islands is clearly unrealistic, but applying the same assumption to both the actual and reference networks provides a common basis for comparison and reveals the effects of network design in recovery.

In this paper, we take the following assumptions about the recovery process:
\begin{itemize}
\item The recovery of supply of each island requires a single crew and is independent between islands;
\item The island restoration time $\Delta t$ is the same for all islands;
\item The travel times between islands are negligible compared to the island restoration time $\Delta t$;
\item The recovery process prioritizes supply of islands in descending order of their expected service loss.
\end{itemize}

Based on the previous assumptions and setting the number of available crews to be one, the cumulative loss can be expressed by:
\begin{equation}
 \mathscr{L}(a,\textbf{h})=\mathbb E_{\textbf{h}}\left[\Delta t\sum_{m=1}^{M}m\,\lambda_m\right],\quad \lambda_1\ge\cdots\ge\lambda_M
 \label{eq:recovery}
\end{equation}
where $\lambda_m \equiv \lambda_m(1 \mid a,\textbf{h})$. 

\subsection{Relative Resilience}
Let the reference be given by a network design $b$ that supplies every vertex of a network $a$, $V_a$, without explicit resilience concerns. Consider the topology of $b$ to be a radial network configuration; for simplicity, let $b$ be a minimum spanning tree (MST) of the complete graph $G=(V_a,\,\cdot\,)$, where edges, $E_b$, are built as overhead with standard robustness. Define relative resilience of a network $a$ as a relative avoided losses measure, as follows:
\begin{equation}
 \mathscr{R}(a,\textbf{h})=1-\frac{\mathscr{L}(a,\textbf{h})}{\mathscr{L}(b,\textbf{h})}
 \label{eq:relative}
\end{equation}

\subsection{Planning for a Resilience Target}

Resilience network planning can be understood as the process of  achieving a predefined relative resilience target $R_{\mathrm{target}}$ at minimal cost.
This planning process can be formulated as follows:
\begin{equation}
\begin{aligned}
\min\quad &C(a)\\
 \mathrm{s.t.}\quad &\mathscr R(a,\mathbf h)\ge R_{\mathrm{target}}
\end{aligned}
\label{eq:planning}
\end{equation}
where $C(a)$ is the incremental investment needed to obtain a network $a$ of resilience $R_{\mathrm{target}}$.

\section{Illustration}
\begin{figure*}[!p]
\centering
\includegraphics[width=.98\textwidth]{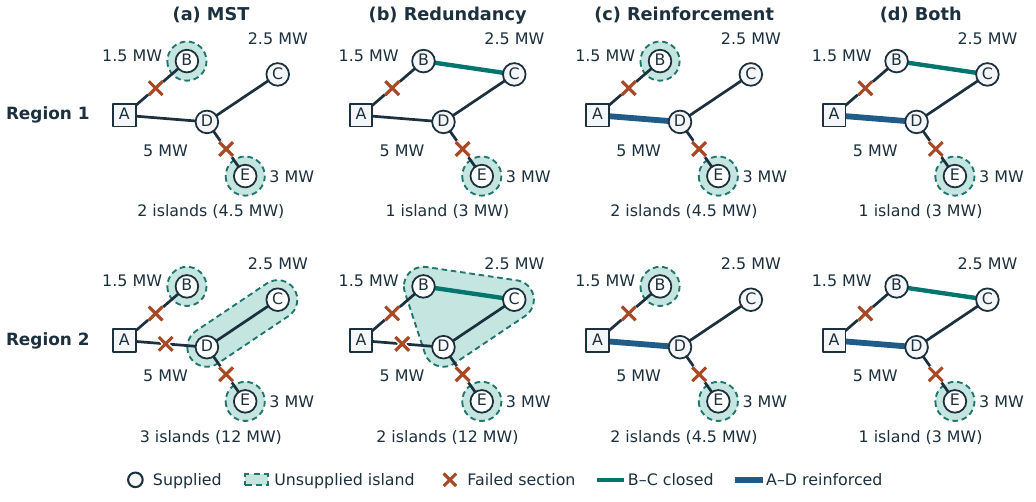}
\caption{Post-switching islands for the reference and the three investment alternatives. A is the substation. Each dashed outline encloses one unsupplied island. The values below each network give the number of islands and their total demand.}\label{fig:designs}
\end{figure*}

Take a national resilience target of 50\%. For illustration purposes consider two identical networks of two different regions,  Region 1 and Region 2, exposed to events $\textbf{h}_1$ and $\textbf{h}_2$, respectively, where $\textbf{h}_1$ represents an event less extreme than $\textbf{h}_2$ (see Fig. \ref{fig:designs}).

\begin{table*}[!p]
\caption{Investment alternatives to achieve national target in each region}
\label{tab:cases}
\centering\small\renewcommand{\arraystretch}{1.2}
\setlength{\tabcolsep}{4.2pt}
\begin{tabular*}{.98\textwidth}{@{}c@{\extracolsep{\fill}}lccccc@{}}
\toprule
\multicolumn{2}{c}{Regional damage} & \multicolumn{1}{c}{National target} &
\multicolumn{4}{c}{Fraction of regional reference loss avoided} \\
\cmidrule(r){1-2}\cmidrule(lr){3-3}\cmidrule(l){4-7}
Region & Line failures & $R_{\mathrm{target}}$ & MST & Redundancy & Reinforcement & Both \\
\midrule
1 & A--B, D--E        & 50\% & 0\% & \textbf{50\%} & 0\%             & 50\% \\
2 & A--B, A--D, D--E & 50\% & 0\% & 16.7\%        & \textbf{66.7\%} & 83.3\% \\
\midrule
\multicolumn{3}{@{}l}{Incremental investment in region} & 0 & $c_{BC}$ & $c_{AD}$ & $c_{BC}+c_{AD}$ \\
\bottomrule
\end{tabular*}
\par\smallskip
\begin{minipage}{.98\textwidth}\footnotesize
Bold indicates the least costly design meeting the target in each region. Adding B--C costs $c_{BC}>0$ and reinforcing A--D costs $c_{AD}>0$.
\end{minipage}
\end{table*}

\begin{figure*}[!p]
\centering
\includegraphics[width=.98\textwidth]{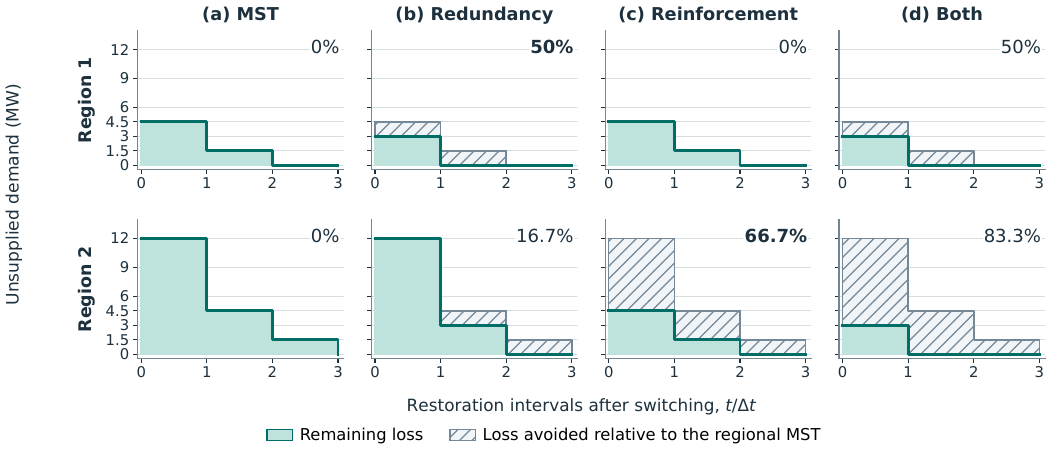}
\caption{Loss curves in restoration intervals. The shaded area is the reference (MST) loss per region. Percentages give the share of losses avoided by each alternative. Bold values indicate least costly compliant designs.}\label{fig:curves}
\end{figure*}

\subsection{Investment Alternatives}

Events considered in the illustration differ on the number of line failures: two failures for Region 1 and three for Region 2.
Alternative solutions considered are the same for both regions, yet fail to deliver the same resilience, as expected (see Table~\ref{tab:cases}).

Figure~\ref{fig:designs} shows the islands that remain after switching. In Region~1, A--B and D--E fail. Region~2 experiences the additional loss of A--D. We consider adding B--C for redundancy, reinforcing A--D or undertaking both measures. 
The added and reinforced lines withstand the event.

Table~\ref{tab:cases} presents the values for the resilience achieved by each network together with the corresponding incremental costs. 

\subsection{Reference Loss}
All delivery points are assumed to have constant demand and unitary weights. In Region~1, the MST leaves E and B unsupplied after the event. Restoring the larger island first reduces the interrupted demand from 4.5 to 1.5~MW. In Region~2, C and D form an additional island of 7.5~MW, leaving all 12~MW unsupplied.

Summing the unsupplied demand over the unit intervals in Fig.~\ref{fig:curves}(a) gives the two reference areas in \eqref{eq:recovery},
\[
\begin{aligned}
 \mathscr{L}(b_1,\textbf{h}_1)&=4.5+1.5=6,\\
 \mathscr{L}(b_2,\textbf{h}_2)&=12+4.5+1.5=18 .
\end{aligned}
\]
On this common time scale, Region~2 must avoid three times as much loss as Region~1 to meet the same national relative target.

\subsection{Least-cost Design}
In Region~1, the additional route B--C allows B to regain supply through C and D. Only E remains unsupplied, with a demand of 3~MW for one interval. Redundancy therefore avoids $1-3/6=50\%$ of the reference loss. Reinforcing A--D provides no further benefit because this line already withstands the event. Adding B--C alone meets the target at the lowest cost.

In Region~2, closing B--C joins B, C and D into a single island without connecting it to the substation. All 12~MW remain unsupplied until the first intervention, after which only the 3~MW at E remain. Redundancy avoids $1-(12+3)/18\simeq16.7\%$ of the reference loss and falls short of the target.

Reinforcing A--D keeps C and D supplied. The remaining loss in Region~2 has the same area as the MST loss in Region~1. Relative to the local MST, reinforcement achieves $1-(4.5+1.5)/18\simeq66.7\%$. Both measures together achieve $1-3/18\simeq83.3\%$. Reinforcement alone meets the target and avoids the additional cost of B--C.

Four combinations of investment alternatives meet the national target, two for each region. Therefore, according to Table \ref{tab:cases}, the  minimum investment for Region 1 is $c_{BC}$ and for Region 2 is $c_{AD}$.
Reinforcing and adding redundancy together would also meet the resilience target but would incur in higher cost. Yet, the operational limitation might justify such higher costs.

\subsection{Operational Assessment}

Once selected the least-cost solution, the DSO may assess the suitability of the restoration time expected based on the operational capacities locally available. It not suitable, alternative solution designs need to be found and higher targets be considered. 

Assuming that the restoration of an island takes, on average, $\Delta t=10 h$, the least-cost solution for Region 2 requires $20 h$ to be completed (cf. Fig \ref{fig:curves}c). If a 20-hour restoration time is unacceptable under national standards and two crews cannot work in parallel in that region, the DSO should consider design (d), which combines reinforcement of line A–D with a new B–C tie for redundancy.

\section{Conclusions}
This paper defines relative resilience as the fraction of expected service loss avoided by a given network, measured against a local reference designed to meet supply without any resilience requirements. It then formulates resilience planning as the problem of minimizing incremental investments needed per region to meet a national relative target.

The choice of the relative target remains a regulatory decision informed by the cost of meeting it and the consequences of the interruptions that would remain. Once that target is set, the metric identifies which  networks fall short, allowing the DSO to select the least-cost combination of investment decisions that closes the gap to the metric threshold.

\renewcommand{\IEEEbibitemsep}{2.25pt plus 0.4375pt}

\bibliographystyle{IEEEtran}
\bibliography{references}

@incollection{ipcc,
  author    = {Seneviratne, Sonia I. and Zhang, Xuebin and Adnan, Muhammad
               and Badi, Wafae and Dereczynski, Claudine and Di Luca, Alejandro
               and Ghosh, Subimal and Iskandar, Iskhaq and Kossin, James
               and Lewis, Sophie and Otto, Friederike and Pinto, Izidine
               and Satoh, Masaki and Vicente-Serrano, Sergio M.
               and Wehner, Michael and Zhou, Botao},
  title     = {Weather and Climate Extreme Events in a Changing Climate},
  booktitle = {Climate Change 2021: The Physical Science Basis},
  editor    = {Masson-Delmotte, V. and Zhai, P. and Pirani, A. and Connors, S. L.
               and P{\'e}an, C. and Berger, S. and Caud, N. and Chen, Y.
               and Goldfarb, L. and Gomis, M. I. and Huang, M. and Leitzell, K.
               and Lonnoy, E. and Matthews, J. B. R. and Maycock, T. K.
               and Waterfield, T. and Yelek{\c{c}}i, O. and Yu, R. and Zhou, B.},
  publisher = {Cambridge University Press},
  address   = {Cambridge, U.K.},
  chapter   = {11},
  pages     = {1513--1766},
  year      = {2021},
  date      = {2021},
  note      = {doi: 10.1017/9781009157896.013}
}

@article{influence,
  author       = {Panteli, Mathaios and Mancarella, Pierluigi},
  title        = {Influence of extreme weather and climate change on the resilience
                  of power systems: Impacts and possible mitigation strategies},
  journal      = {Electric Power Systems Research},
  shortjournal = {Electr. Power Syst. Res.},
  volume       = {127},
  pages        = {259--270},
  year         = {2015},
  month        = oct,
  date         = {2015-10},
  url          = {https://www.sciencedirect.com/science/article/pii/S037877961500187X},
  note         = {doi: 10.1016/j.epsr.2015.06.012}
}

@article{rice,
  author       = {Rice, Julian R. and Balaguru, Karthik and Staid, Andrea
                  and Xu, Wenwei and Judi, David R.},
  title        = {Projected increases in tropical cyclone-induced {U.S.}
                  electric power outage risk},
  journal      = {Environmental Research Letters},
  shortjournal = {Environ. Res. Lett.},
  volume       = {20},
  number       = {3},
  eid          = {034030},
  year         = {2025},
  month        = mar,
  date         = {2025-03},
  note         = {Art. no. 034030, doi: 10.1088/1748-9326/adad85}
}

@techreport{ieee,
  author      = {{IEEE PES Industry Technical Support Task Force}},
  title       = {The Definition and Quantification of Resilience},
  institution = {IEEE Power \& Energy Society},
  type        = {Tech. Rep.},
  number      = {PES-TR65},
  year        = {2018},
  month       = apr,
  date        = {2018-04-06},
  url         = {https://resourcecenter.ieee-pes.org/publications/technical-reports/pestr0065_04-18},
  note        = {doi: 10.17023/k3v1-2h47}
}

@article{cigre,
  author       = {Ciapessoni, E. and Cirio, D. and Pitto, A. and Van Harte, M.
                  and Panteli, Mathaios},
  title        = {Power system resilience: Definition, features and properties},
  journal      = {{CIGRE} Science \& Engineering},
  shortjournal = {CIGRE Sci. Eng.},
  number       = {30},
  year         = {2023},
  month        = oct,
  date         = {2023-10},
  url          = {https://cse.cigre.org/cse-n030/power-system-resilience-definition-features-and-properties.html}
}

@article{paul,
  author       = {Paul, Shuva and Poudyal, Abodh and Poudel, Shiva and Dubey, Anamika
                  and Wang, Zhaoyu},
  title        = {Resilience assessment and planning in power distribution systems:
                  Past and future considerations},
  journal      = {Renewable and Sustainable Energy Reviews},
  shortjournal = {Renew. Sustain. Energy Rev.},
  volume       = {189},
  part         = {B},
  eid          = {113991},
  year         = {2024},
  month        = jan,
  date         = {2024-01},
  note         = {Art. no. 113991, doi: 10.1016/j.rser.2023.113991}
}

@article{panteli,
  author       = {Panteli, Mathaios and Mancarella, Pierluigi and Trakas, Dimitris N.
                  and Kyriakides, Elias and Hatziargyriou, Nikos D.},
  title        = {Metrics and Quantification of Operational and Infrastructure
                  Resilience in Power Systems},
  journal      = {{IEEE} Transactions on Power Systems},
  shortjournal = {IEEE Trans. Power Syst.},
  volume       = {32},
  number       = {6},
  pages        = {4732--4742},
  year         = {2017},
  month        = nov,
  date         = {2017-11},
  note         = {doi: 10.1109/TPWRS.2017.2664141}
}

@article{ahmad,
  author       = {Ahmad, Arslan and Dobson, Ian},
  title        = {Towards Using Utility Data to Quantify How Investments Would Have
                  Increased the Wind Resilience of Distribution Systems},
  journal      = {{IEEE} Transactions on Power Systems},
  shortjournal = {IEEE Trans. Power Syst.},
  volume       = {39},
  number       = {4},
  pages        = {5956--5968},
  year         = {2024},
  month        = jul,
  date         = {2024-07},
  note         = {doi: 10.1109/TPWRS.2023.3342729}
}

@article{tan,
  author       = {Tan, Yushi and Das, Arindam K. and Arabshahi, Payman
                  and Kirschen, Daniel S.},
  title        = {Distribution Systems Hardening Against Natural Disasters},
  journal      = {{IEEE} Transactions on Power Systems},
  shortjournal = {IEEE Trans. Power Syst.},
  volume       = {33},
  number       = {6},
  pages        = {6849--6860},
  year         = {2018},
  month        = nov,
  date         = {2018-11},
  note         = {doi: 10.1109/TPWRS.2018.2836391}
}

@article{yin,
  author       = {Yin, Maoyuan and Mart{\'i}nez Cese{\~n}a, Eduardo Alejandro
                  and Kuriakose, Jaise},
  title        = {Resilience-oriented distribution network investment planning
                  framework under windstorm uncertainties with explicit economic valuation},
  journal      = {Electric Power Systems Research},
  shortjournal = {Electr. Power Syst. Res.},
  volume       = {262},
  eid          = {113592},
  year         = {2027},
  month        = jan,
  date         = {2027-01},
  note         = {Art. no. 113592, published online June 30, 2026, doi: 10.1016/j.epsr.2026.113592}
}

@article{sadeghian,
  author       = {Sadeghian-Jahromi, Mohammad and Fotuhi-Firuzabad, Mahmud
                  and Fattaheian-Dehkordi, Sajjad and Wang, Fei and Lehtonen, Matti},
  title        = {Simultaneous planning of distribution automation and battery energy
                  storage systems for improving resilience of distribution network},
  journal      = {Sustainable Energy, Grids and Networks},
  shortjournal = {Sustain. Energy Grids Netw.},
  volume       = {42},
  eid          = {101709},
  year         = {2025},
  month        = jun,
  date         = {2025-06},
  note         = {Art. no. 101709, doi: 10.1016/j.segan.2025.101709}
}

@article{levi,
  author       = {Levi, V. and Strbac, G. and Allan, R. N.},
  title        = {Assessment of performance-driven investment strategies of
                  distribution systems using reference networks},
  journal      = {{IEE} Proceedings -- Generation, Transmission and Distribution},
  shortjournal = {IEE Proc. Gener. Transm. Distrib.},
  volume       = {152},
  number       = {1},
  pages        = {1--10},
  year         = {2005},
  month        = jan,
  date         = {2005-01},
  note         = {doi: 10.1049/ip-gtd:20041109}
}

@IEEEtranBSTCTL{IEEEnameLimit,
  CTLuse_url               = {no},
  CTLuse_forced_etal       = {yes},
  CTLmax_names_forced_etal = {6},
  CTLnames_show_etal       = {1}
}

@article{reed_methodology_2009,
  title = {Methodology for {Assessing} the {Resilience} of {Networked} {Infrastructure}},
  volume = {3},
  issn = {1937-9234},
  url = {https://ieeexplore.ieee.org/document/4912342},
  doi = {10.1109/JSYST.2009.2017396},
  number = {2},
  urldate = {2026-11-24},
  journal = {IEEE Systems Journal},
  author = {Reed, Dorothy A. and Kapur, Kailash C. and Christie, Richard D.},
  month = jun,
  year = {2009},
  pages = {174--180},
}

\end{document}